\documentclass[%
reprint, longbibliography, amsmath,amssymb, aps, prb]{revtex4-2}

\usepackage{geometry}
\usepackage{xr-hyper}
\usepackage{booktabs}
\usepackage{multirow}
\usepackage{tabularx}
\usepackage{graphicx}
\usepackage{caption}
\usepackage{subcaption}
\usepackage{dcolumn}
\usepackage{bm}
\usepackage{indentfirst}
\DeclareUnicodeCharacter{2032}{$^{\prime}$}

\usepackage{hyperref}
\hypersetup{
	colorlinks=true,
	linkcolor=blue,
	citecolor=blue,
	urlcolor=blue,
	pdfborder={0 0 0}
}

\begin{document}
	
	\preprint{APS/123-QED}
	
	\title{Polarization switching kinetics and domain wall motion dynamics in new sliding ferroelectric material \text{CdI\textsubscript{2}}}
	\author{Jiawei Song\textsuperscript{1}}
	\author{Fengfeng Ye\textsuperscript{1}}
	\affiliation{Frontier Institute of Science and Technology, State Key Laboratory of Electrical Insulation and Power Equipment, Xi’an Jiaotong University, Xi’an 710049, People's Republic of China}
	\author{Gaoyang Gou\textsuperscript{1}}
	\email{Corresponding author. Email: gougaoyang@mail.xjtu.edu.cn }
	\affiliation{Frontier Institute of Science and Technology, State Key Laboratory of Electrical Insulation and Power Equipment, Xi’an Jiaotong University, Xi’an 710049, People's Republic of China}
	
	\date{\today}

	\begin{abstract}
		Sliding ferroelectrics, formed by combining the nonpolar two-dimensional
		(2D) monolayers in specific interlayer stacking sequences, exhibit
		sliding ferroelectricity with unique functionality and application
		potential. For their practical applications as minimized electronic
		devices,
		sliding ferroelectric materials with ultrafast polarization switching
		responses are highly desirable. Revealing the electric field driven
		polarization switching dynamics of sliding ferroelectrics requires
		deciphering the complex domain wall (DW) configurations and exploring how DW motion mediates the polarizations switching. In this work, the electric field driven
		polarization switching dynamics in the hexagonal $\mathrm{CdI_2}$
		bilayer, a newly identified and experimentally synthesized 2D sliding ferroelectric
		material, have been investigated by combining first principles calculations
		and large-scale molecular dynamics (MD) simulations based on the Deep
		Potential (DP). The tensorial nature of off-diagonal Born
		effective charge (BEC) components and deterministic role of
		DW motion induced polarization switching have been demonstrated for the
		$\mathrm{CdI_2}$ bilayer: formation of a lower symmetry DW structure acts as
		the intermediate that converts the vertical electric field into the net
		sliding driving force. Owing to the superlubric motion of DW, a high DW velocity is predicted for the $\mathrm{CdI_2}$ bilayer, whose
		upper limit is governed by the group velocity of transverse acoustic
		(TA) phonon mode. On the basis of general symmetry analysis and coherent phonon wave-packet model, a practical guideline has been proposed
		for exploring sliding ferroelectrics with ultrafast DW velocity and device
		response speed.
	\end{abstract}
	\maketitle
	
	\section{Introduction}
	Ferroelectric materials, characterized by the switchable spontaneous polarizations, have the important technical applications as nonvolatile memory, sensors, nonlinear optical devices \cite{ref1,ref2}. Driven by the continuous demand for miniaturization of ferroelectric
	devices, conventional ferroelectric perovskite oxides face the fundamental
	limits when scaled down to ultimate thicknesses: their out-of-plane
	polarizations are significantly suppressed or completely eliminated by
	the depolarization field, surface reconstruction, or interfacial dead
	layers \cite{ref3,ref4}. The emergence of sliding ferroelectricity in 2D van
	der Waals (vdW) layered materials offers an alternative strategy for
	achieving stable out-of-plane ferroelectricity down to the atomic
	thickness: when two nonpolar monolayers are stacked in a specific
	interlayer registry, out-of-plane polarization appears via interlayer
	charge redistribution, whose orientation can be reversed by the
	relative sliding of adjacent monolayers without involving net ionic
	polar displacement \cite{ref49,ref45}. To date, room temperature stable sliding
	ferroelectricity with ultralow switching barriers have been reported in
	a broad family of 2D materials, including h-BN bilayers \cite{ref5,ref6},
	$\gamma$-InSe \cite{ref7}, $\gamma$-GaSe \cite{ref8}, and
	transition-metal dichalcogenides such as 3R-MoS$_2$ \cite{ref9},
	$T_{d}$-MoTe$_2$ \cite{ref10}, 1T$'$-WTe$_2$ \cite{ref11}, ReS$_2$ \cite{ref12},
	and ReSe$_2$ \cite{ref13}. Applications of sliding ferroelectrics as
	fatigue-resistant, low-power-consumption nonvolatile memory devices
	have also been experimentally realized \cite{ref14,ref15}.\\
	\begin{figure*}[t]
		\centering
		\includegraphics[width=1\textwidth]{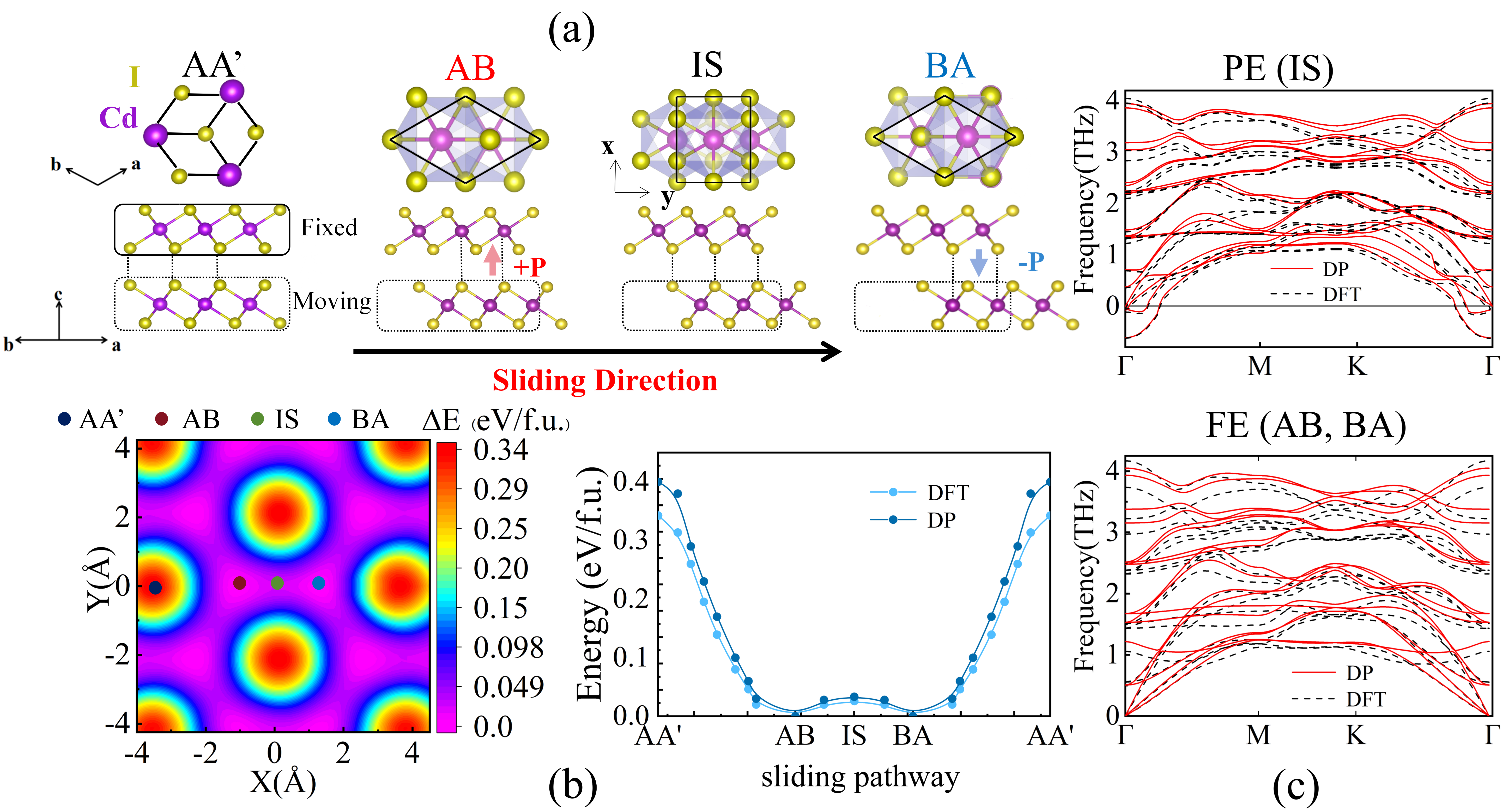}
		\caption{Crystal structure and interlayer sliding induced out-of-plane polarization in CdI$_2$ bilayer. (a) Atomic structures for CdI$_2$ bilayer in \textit{AA}$^\prime$, \textit{AB} and \textit{BA}
			interlayer stacking. The transition from \textit{AB}- to \textit{BA}-stacked bilayer
			structure can be realized via sliding two CdI$_2$ monolayers along the
			diagonal direction, passing through the intermediate state (IS) in
			orthorhombic symmetry. (b) Potential energy surface (PES) associated with interlayer sliding
			of two monolayers among the (001) crystallographic plane of CdI$_2$
			bilayer. The interlayer sliding pathway that interconnects \textit{AA}$^\prime$-,
			\textit{AB}- and \textit{BA}-stacked CdI$_2$ bilayer structures is also provided. The IS
			phase is located at the saddle point separating the ground-state stable
			bilayer structures in \textit{AB} and \textit{BA} stacking. (c) The simulated phonon spectra for \textit{AB} (\textit{BA})-stacked and IS configurations of CdI$_2$ bilayer.}
		\label{fig1}
	\end{figure*}
	The device performance of sliding ferroelectrics relies on
	field-driven polarization switching dynamics, in particular how
	sliding ferroelectricity responds to the applied vertical electric
	field \cite{ref16}. Specifically, field-driven
	switching of sliding ferroelectricity is facilitated by interlayer
	sliding along the in-plane directions, where the vertical electric
	field and the sliding driving force are coupled through non-zero
	off-diagonal BEC components \cite{ref42}. Based on symmetry arguments,
	in hexagonal sliding ferroelectrics such as the h-BN bilayer, their
	ferroelectric single domains with out-of-plane polarizations and
	$C_3$ rotation symmetry are free of off-diagonal BEC components.
	Formation of lower-symmetry DW structures can activate off-diagonal
	BEC components, converting the vertical electric field into sliding
	driving forces \cite{ref32}. Consequently, polarization switching of
	hexagonal sliding ferroelectrics is governed by DW motion rather than
	homogeneous sliding of individual monolayers \cite{ref17}. Simulating the
	complex DW configurations and treating the dynamic BEC components that
	evolve with the motion of DWs requires computational methods beyond
	first-principles calculations, which are only capable of simulating
	systems containing several primitive units. Recent MD simulations based on DP method performed on hexagonal sliding ferroelectrics have revealed their DWs have the width of a few nanometers, an order of magnitude
	wider than typical ferroelectric perovskite DWs \cite{ref19}, yet they
	propagate at ultrahigh velocities of up to $\sim$4000~m/s, much faster than those from ferroelectric perovskites \cite{ref18}.
	The DW velocity of sliding
	ferroelectrics is not inversely related to the DW width. Then which
	physical quantity truly determines the upper limit of the DW velocity?\\
	\indent To address the question raised above, we investigated the dynamic
	properties associated with polarization switching and DW motion in the
	$\mathrm{CdI_2}$ bilayer, a new hexagonal sliding
	ferroelectric material we identified. Based on first-principles calculations and
	symmetry analysis, we show that single ferroelectric domains of the
	$\mathrm{CdI_2}$ bilayer are immune to the vertical electric field. The
	orthorhombic intermediate phase formed around DW region acts as
	the medium that converts the vertical electric field into the net
	sliding driving force, so that polarization switching is
	deterministically governed by DW motion. Our large scale DPMD simulations incorporate the dynamic
	off-diagonal BEC components, revealing the superlubric DW motion
	characteristics: DWs accelerate under the electric field, approaching
	the upper limit upon cooling or poling by a strong electric field. We
	further demonstrate the group velocity of transverse acoustic (TA) phonon as a fundamental
	upper limit governing the DW velocity, which well explains the slower
	DW velocity predicted for the $\mathrm{CdI_2}$ bilayer. Our results
	clearly establish light elements and strong in-plane stiffness as
	general criteria for screening hexagonal sliding ferroelectrics with
	ultrafast DW velocity and device response speed.
	
	\section{Results and Discussion}
	\subsection{Single domain and static properties}
	Cadmium iodide (CdI$_2$) characterizes a 2D vdW layered structural framework, where the closely packed monolayers are assembled in different stacking sequences. Inside each CdI$_2$ monolayer, Cd cations are coordinated with six neighboring I anions, forming CdI$_6$ octahedron with corner-sharing connectivity. CdI$_2$ monolayer adopts the centrosymmetric hexagonal symmetry, resembling a structural analogue of 2D layered transition metal dichalcogenides in 1T phase \cite{ref20}. Depending on the interlayer stacking sequence and packing arrangement, bulk CdI$_2$ exhibits rich structural polytypes with long periodicity along the out-of-plane direction \cite{ref21,ref22}. Specifically, 4H polytype in the hexagonal $P6_3mc$ space group is determined to be the most common bulk phase of CdI$_2$ \cite{ref23}. Non-centrosymmetric $P3m1$ and $R3m$ space groups are assigned for the trigonal (e.g., polytypes 18H$_6$, 22H$_2$, 22H$_3$, 24H$_7$, 28H$_5$, 30H$_5$ etc.) and rhombohedral (e.g., polytypes 36R$_3$, 36R$_4$) CdI$_2$ phases, respectively. The centrosymmetric phase in $P\bar{3}m1$ space group corresponds to the 2H-CdI$_2$ polytype \cite{ref24}. Clearly, assembling the centrosymmetric CdI$_2$ monolayers in specific stacking registries can produce out-of-plane polarizations in those bulk CdI$_2$ phases with $P6_3mc$, $P3m1$, or $R3m$ symmetry. Such stacking sequence dependent vertical polarization is a structural signature of potential sliding ferroelectricity in 2D multilayers with reduced dimension \cite{ref25}. In experiment, 2D CdI$_2$ multilayers with potential sliding ferroelectricity can be directly exfoliated from the non-centrosymmetric bulk CdI$_2$ phase \cite{ref26}.
	
	In order to explore the sliding ferroelectricity that may appear in
	multilayered CdI$_2$, 2D CdI$_2$ bilayer is chosen as a typical material
	platform for investigations. Considering the structural complexity
	arising from the rich interlayer stacking sequence and packing arrangement
	within CdI$_2$ bulk, CdI$_2$ bilayer could accommodate the diverse
	structural phases in different interlayer stacking, with or without
	out-of-plane polarization. In this context, we first simulate the potential energy surface (PES) associated with interlayer sliding between two adjacent CdI$_2$ monolayers, where the stable ground-state and metastable phases (intermediate states) in the CdI$_2$ bilayer can all be clearly identified.\\
	\begin{figure*}[t]
		\centering
		\includegraphics[width=0.8\textwidth]{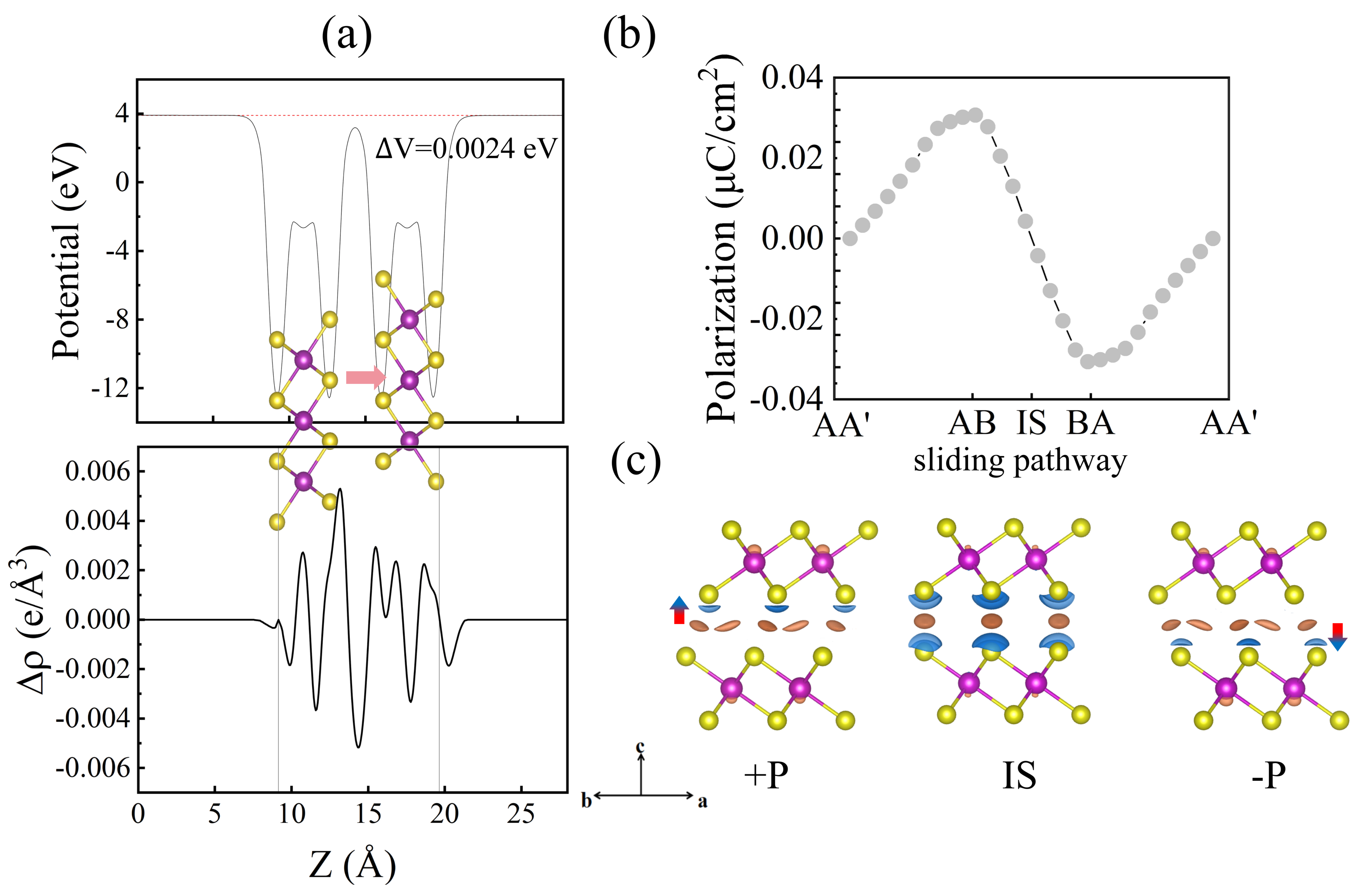}
		\caption{Electronic origin and polarization magnitude of sliding ferroelectricity in the 2D CdI$_2$ bilayer: (a) Simulated plane-averaged electrostatic potential (top) for the $+P$ state of
			CdI$_2$ bilayers, where the out-of-plane polarization manifests as the non-zero
			potential offset between the two ends. The planar-averaged screening charge
			$\Delta\rho$ (bottom) along the out-of-plane direction for the $+P$ state of the
			FE-CdI$_2$ bilayer; (b) Variation of polarization magnitude for different structural configurations
			along the interlayer sliding pathway of the CdI$_2$ bilayer; (c) The interlayer charge density for the $\pm P$ states and IS phase of the
			CdI$_2$ bilayer. The orange and blue isosurface plots have the isovalue of
			$\pm 1.778\times10^{-4}~e/\mathrm{bohr}^3$. The net interlayer
			dipoles develop in the $\pm P$ states but completely cancel out in the
			centrosymmetric IS phase.}
		\label{fig2}
	\end{figure*}
	\begin{table*}[htbp]
		\captionsetup{justification=raggedright, singlelinecheck=false}
		\begin{minipage}{\textwidth}
			\renewcommand{\arraystretch}{2.2}
			\small
			\caption{The layer-resolved independent BEC tensors for Cd and I atoms in the FE and PE states of the CdI$_2$ bilayer. The Wyckoff positions and site symmetry operations are also provided.}
			\label{tab:1}
			\centering
			\resizebox{\textwidth}{!}{
				\begin{tabular}{c c c c c c}
					\toprule
					& \textbf{Atoms} & \textbf{Wyckoff} & \textbf{Symmetry} & \textbf{BEC tensor} & \textbf{BEC tensor} \\
					& & \textbf{positions} & \textbf{operations} & \textbf{(upper layer)} & \textbf{(lower layer)} \\
					\midrule
					\multirow{2}{*}{\shortstack{\textbf{FE}\\\textbf{(\textit{AB} \& \textit{BA})}\\\textbf{in}\\\textbf{$P3m1$}\\\textbf{space}\\\textbf{group}}}
					& Cd & 2b & $C3_{z}^{+}$, $C3_{z}^{-}$, $m_{(2\bar{1}\bar{1}0)}$, $m_{(11\bar{2}0)}$, $m_{(1\bar{2}10)}$ &
					$\begin{pmatrix} 2.95 & 0 & 0 \\ 0 & 2.95 & 0 \\ 0 & 0 & 1.85 \end{pmatrix}$ &
					$\begin{pmatrix} 2.95 & 0 & 0 \\ 0 & 2.95 & 0 \\ 0 & 0 & 1.85 \end{pmatrix}$ \\
					\cmidrule{2-6}
					& I & 2a & $C3_{z}^{+}$, $C3_{z}^{-}$, $m_{(2\bar{1}\bar{1}0)}$, $m_{(11\bar{2}0)}$, $m_{(1\bar{2}10)}$ &
					$\begin{pmatrix} -1.46 & 0 & 0 \\ 0 & -1.46 & 0 \\ 0 & 0 & -0.93 \end{pmatrix}$ &
					$\begin{pmatrix} -1.46 & 0 & 0 \\ 0 & -1.46 & 0 \\ 0 & 0 & -0.93 \end{pmatrix}$ \\
					\midrule
					\multirow{2}{*}{\shortstack{\textbf{PE}\\\textbf{(IS)}\\\textbf{in}\\\textbf{$Cmce$}\\\textbf{space}\\\textbf{group}}}
					& Cd & 4a & $2_{[100]}$, $\bar{1}$, $m_{(100)}$ &
					$\begin{pmatrix} 2.98 & 0 & 0 \\ 0 & 2.92 & 0.45 \\ 0 & -0.87 & 1.87 \end{pmatrix}$ &
					$\begin{pmatrix} 2.98 & 0 & 0 \\ 0 & 2.92 & -0.45 \\ 0 & 0.87 & 1.87 \end{pmatrix}$ \\
					\cmidrule{2-6}
					& I & 8f & $m_{(100)}$ &
					$\begin{pmatrix} -1.49 & 0 & 0 \\ 0 & -1.46 & -0.78 \\ 0 & 0.82 & -0.94 \end{pmatrix}$ &
					$\begin{pmatrix} -1.49 & 0 & 0 \\ 0 & -1.46 & 0.78 \\ 0 & -0.82 & -0.94 \end{pmatrix}$ \\
					\bottomrule
				\end{tabular}
			}
			\par\vspace{2pt}
		\end{minipage}
	\end{table*}
	The \textit{AA}$'$-stacked CdI$_2$ bilayer, composed of two monolayers related by mirror operation normal to  $c$ axis (shown in Fig.~\ref{fig1}(a)), is selected as the high-symmetry reference phase. The PES is obtained by recording the variation of system energy when the bottom monolayer of \textit{AA}$^\prime$-stacked CdI$_2$ bilayer is sliding among the crystallographic (001) plane and the top monolayer remains stationary. Figure~\ref{fig1}(b) shows the simulated interlayer sliding PES, where the \textit{AA}$'$-stacked structure locates at the highly unfavorable energy grid point. After sliding along the diagonal $[\overline{1}10]$ crystallographic direction (the preferred interlayer sliding direction), CdI$_2$ bilayer can be stabilized in two stable states with reversed interlayer stacking sequences (denoted \textit{AB} or \textit{BA} stacking). In either \textit{AB}- or \textit{BA}-stacked bilayer structure, Cd cations from the top (bottom) monolayer lie directly above (below) I anions of the neighboring monolayer, breaking spatial inversion symmetry and producing net polarization along the $+c$ or $-c$ direction. Switching vertical polarization between bilayer structures in \textit{AB} and \textit{BA} stacking can be realized via interlayer sliding across the intermediate state (IS), encountering an overall interlayer sliding energy barrier of 26 meV/f.u. The IS of CdI$_2$ bilayer characterizes a centrosymmetric orthorhombic $Cmce$ space group, where anions from one monolayer are in coplanar alignment with anions from the other monolayer. 
	
	Figure~\ref{fig1}(c) shows the simulated phonon spectra for \textit{AB}-, \textit{BA}-stacked structures and IS configurations of CdI$_2$ bilayer. Clearly, the IS phase exhibits a soft phonon mode with imaginary frequency ($\omega=-20.5~\mathrm{cm}^{-1}$), corresponding to a structural instability associated with interlayer sliding along $[\overline{1}10]$ crystallographic direction. Meanwhile, \textit{AB}- and \textit{BA}-stacked bilayers are the vibrational stable structures free of structural instability. In this context, IS can be identified as the paraelectric (PE) state, while \textit{AB}- and \textit{BA}-stacked structures correspond to two ferroelectric (FE) states with opposite out-of-plane polarizations for sliding ferroelectric CdI$_2$ bilayer. Switching polarizations between $\pm P$ states of CdI$_2$ bilayer across
	the PE (IS) phase via interlayer sliding along the preferable sliding
	pathway has a typical double-well potential profile.
	\begin{figure*}[t]
		\centering
		\includegraphics[width=1\textwidth]{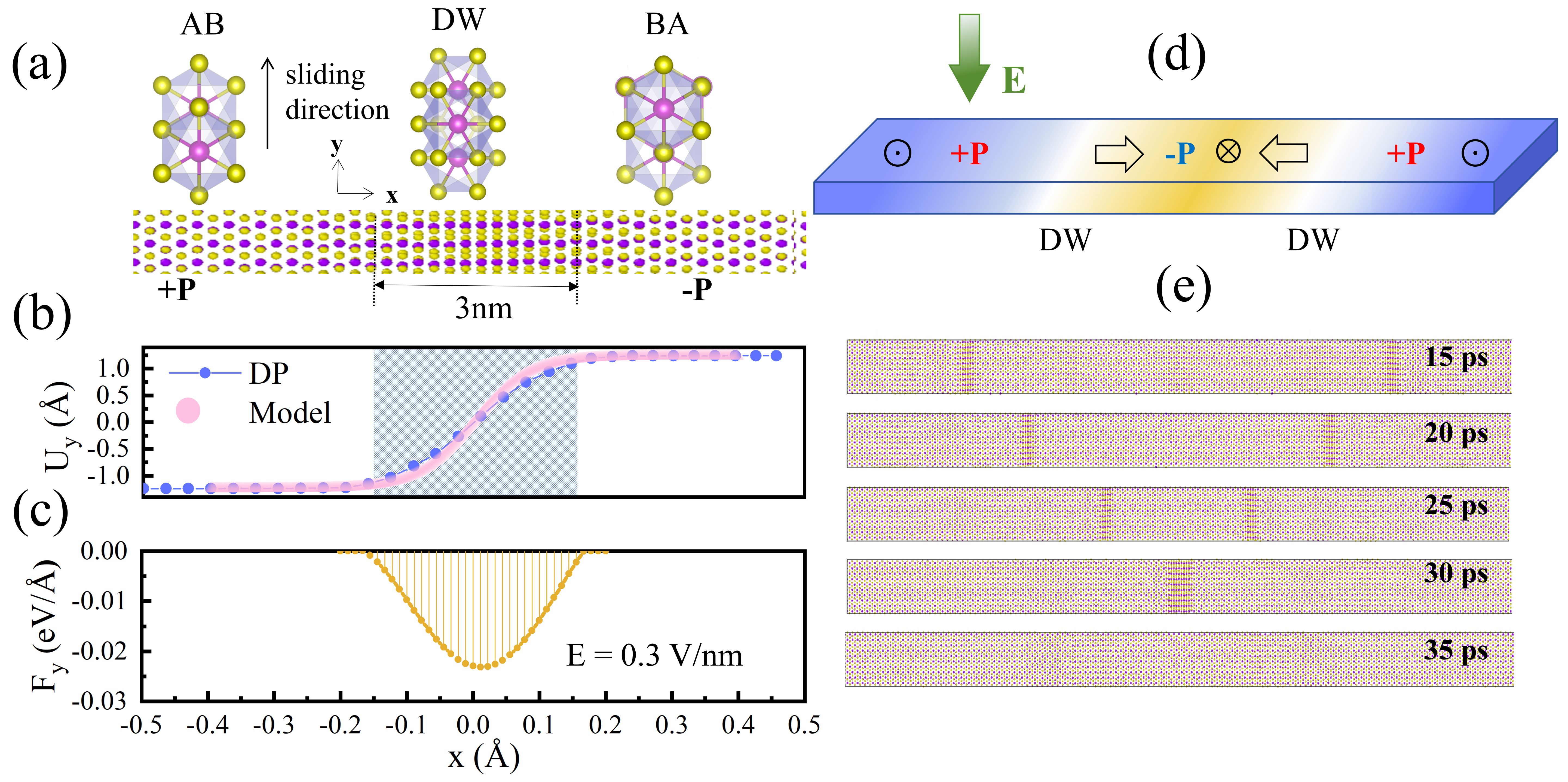}
		\caption{DW configurations and DW motion induced switching of sliding
			ferroelectricity in $\mathrm{CdI_2}$ bilayer. (a) Atomic structure of $\Sigma_0$-type DWs separating $+P$ and $-P$ single domains, which are characterized by the
			sliding vectors $\mathbf{u}=(0,0)$ and $\mathbf{u}=(0,u_0)$,
			respectively. DW configuration has the structural characters similar to PE state, orientated along $y$ axis parallel to interlayer sliding direction. (b) Variation of the sliding vector along $y$ direction as a
			function of the distance $x$ from DW. The results predicted by the DP
			model can be well fitted by the analytical function derived from the
			one-dimensional elastic theory model (pink line). Note that only half of the
			DW supercell is shown. (c) Profile of the net driving force $F_{y}$ acting on the bottom $\mathrm{CdI_2}$
			monolayer under $E_{z} = 0.3\ \mathrm{V/nm}$. Only atoms around DW experience the net driving forces along the interlayer sliding direction. (d) Schematic diagram of electric field driven DW motion and polarization
			switching in $\mathrm{CdI_2}$ bilayer. (e) Time-dependent evolution of the DW supercell containing twin
			$\Sigma_0$ DWs under $E_{z} = 0.03\ \mathrm{V/nm}$,
			predicted by DPMD simulations performed around 300~K. The
			annihilation of the twin DWs occurs around 30~ps, after that the
			bilayer system transforms into a single-domain state.}
		\label{fig3}
	\end{figure*}
	
	Besides the structural characters, the microscopic mechanism responsible for
	the spontaneous sliding ferroelectricity in the CdI$_2$ bilayer has also been
	examined. For the FE-CdI$_2$ bilayer without out-of-plane periodicity, the
	vertical polarization induced by sliding ferroelectricity can generate a
	non-zero electrostatic potential offset between two ends of the bilayer
	(see the plane-averaged electrostatic potential plot in Fig.~\ref{fig2}(a)). Moreover,
	by integrating the plane-averaged screening charge $\Delta\rho$ (the
	planar-averaged charge difference between the FE and PE states, shown in
	the bottom panel of Fig.~\ref{fig2}(a)) along the out-of-plane direction, the
	polarization magnitude $P$ of the FE-CdI$_2$ bilayer can be rigorously
	determined \cite{ref27,ref28}. 
	
	Fig.~\ref{fig2}(b)
	displays the variation of the polarization magnitude for different structural
	configurations along the interlayer sliding pathway of the CdI$_2$ bilayer.
	Owing to the mirror plane normal to the $c$ axis in the \textit{AA}$^\prime$-stacked
	structure and IS phase of the CdI$_2$ bilayer, their polarization
	magnitudes are exactly zero. During the transition from $+P$ state with
	\textit{AB} stacking to $-P$ state of the CdI$_2$ bilayer, the polarization
	magnitude $P$ decreases smoothly from a positive to a negative value.
	Overall, the FE-CdI$_2$ bilayer has an experimentally detectable $P$ of
	0.023~$\mu$C/cm$^2$, comparable to that of the sliding ferroelectric WTe$_2$
	bilayer ($P \approx 0.03~\mu$C/cm$^2$) \cite{ref11}. Similar to other sliding
	ferroelectric materials \cite{ref28}, the
	interlayer electronic coupling and formation of interlayer
	dipoles are indispensable for sliding ferroelectricity. Fig.~\ref{fig2}(c) shows our
	simulated differential charge density contour plots of the CdI$_2$ bilayer
	relative to two isolated monolayers, where the charge accumulation and
	depletion arising from the as-formed interlayer dipoles are marked in
	orange and blue, respectively. The interlayer dipoles in $\pm P$ states
	of the CdI$_2$ bilayer are oriented along exactly the same direction with the
	spontaneous polarization, indicating the dominant contribution of the
	interlayer dipoles to the sliding ferroelectricity. In contrast, the net
	interlayer dipole is completely cancel out in the PE (IS) state with the
	centrosymmetric interlayer charge distribution.
	
	\subsection{Domain wall and polarization switching dynamic properties}
	As far as the dynamic properties associated with electric field driven
	polarization switching of ferroelectrics are concerned, the
	formation of DW and DW motion induced polarization switching in
	CdI$_2$ bilayer should be well addressed and accurately simulated. Typical
	sliding ferroelectric materials usually have DW width about a few nanometers,
	and polarization switching occurs over the timescale of picosecond \cite{ref29}. Performing
	MD simulations on ultra-large supercell containing the complex DW
	configurations up to pico-second timescale is absolutely beyond the
	computational capacity of conventional DFT calculations. Deep neural network
	based interatomic potential model can well address the computational gap
	between accurate DFT calculations and large-scale MD simulations \cite{ref46}. Based on
	training database obtained from DFT calculations, followed by the iterative
	training, exploration and labelling procedures (see Fig.~\ref{figS1} for details), DP
	model with quantum accuracy is generated for CdI$_2$ bilayer. Our well trained
	DP model can predict static properties of CdI$_2$ bilayer, including the total
	energies, atomic forces, interlayer sliding energy pathway and PES (Fig.~\ref{figS2}
	and Fig.~\ref{fig1}(b)) with the accuracy comparable to DFT results. The accuracy of
	DP model is further validated by reproducing DFT phonon spectra for both PE
	and FE phases of CdI$_2$ bilayer (Fig.~\ref{fig1}(c)). Therefore, the thermodynamic
	properties associated with polarization switching and DW motion of
	CdI$_2$ bilayer under electric field and finite temperature can be accurately
	predicted by performing large-scale DPMD simulations.
	
	Switching the out-of-plane polarization of CdI$_2$ bilayer is facilitated by
	interlayer sliding along the in-plane direction, where the driving force along
	the interlayer sliding direction is required~\cite{ref42}. According to the
	definition of BEC tensor~\cite{ref43,ref44}: 
	\begin{equation}
		Z_{ij}^{*} = \frac{\partial F_j}{\partial E_i},
		\label{eq:Zij}
	\end{equation}
	atomic force $F_j$ and electric field $E_i$ are related by BEC component
	$Z^{*}_{ij}$, where indexs $i$ and $j$ indicate the directions under Cartesian
	coordinations. Clearly, only the nonzero off-diagonal BEC components $Z_{zx}^{*}$
	and $Z_{zy}^{*}$ can interconnect the vertical electric field $E_z$ and in-plane
	interlayer sliding driving forces ($F_{x/y} = Z_{zx/zy} \times E_z$) \cite{ref32}. However, owing to the
	symmetry restriction imposed by Neumann's principle, BEC tensors of CdI$_2$
	bilayer with hexagonal symmetry exhibit the tensorial nature, where the nonzero
	off-diagonal BEC components are determined by the atomic local environment and
	site symmetry operations \cite{ref17,ref48}.
	
	Table~1 tabulates the simulated atomic BEC tensors for CdI$_2$ bilayer in
	different structural phases. For FE state (single domain) with either \textit{AB} or \textit{BA}
	stacking, there are only the non-zero diagonal BEC components
	($Z_{xx} = Z_{yy}$, $Z_{zz} \neq 0$), as a result of the synergistic symmetry
	requirement imposed by $C_3$ rotation and mirror operations
	(see Supplemental Material for detailed derivations). Off-diagonal BEC
	components for Cd and I atoms are activated in PE state without out-of-plane
	$C_3$ symmetry, leading to net driving forces along in-plane direction:
	$F_y = E_z \times \bigl[Z_{zy}(\mathrm{Cd}) + 2\,Z_{zy}(\mathrm{I})\bigr]$.
	Moreover, acoustic sum rule requires that sum of BEC components $Z_{zy}$ for
	atoms from top monolayer should be exactly opposite to that from bottom layer
	($\sum^{\mathrm{top}} Z_{zy}(\mathrm{Cd}, \mathrm{I})
	= -\sum^{\mathrm{bottom}} Z_{zy}(\mathrm{Cd}, \mathrm{I})$), top and bottom
	CdI$_2$ monolayers therefore slide along the opposite planar directions driven
	by the vertical electric field $E_z$.
	
	Off-diagonal BEC components interconnecting the vertical electric field and interlayer
	sliding driving force are phase dependent and highly sensitive to the local
	atomic environment. Quantitatively determining $Z_{zy}$ components for
	different bilayer configurations during the electric field driven interlayer
	sliding process is mandatory. To this end, we simulate the variation of
	$Z_{zy}$ components for Cd and I atoms from bottom monolayer as a function of
	in-plane sliding displacement $\mathbf{u} = (u_x,\,u_y)$ relative to the top
	layer (displayed in Fig.~\ref{figS3}(a)) using density functional perturbation theory (DFPT) method. Based on the linear least-squares fitting scheme, analytical functions $Z_{zy}(u_x,\,u_y)$ are fitted to accurately reproduce $Z_{zy}$ coefficients predicted by DFPT calculations (see
	Fig.~\ref{figS3}(b) and Supplement Materials for details). Using the analytical
	functions $Z_{zy}(u_x,\,u_y)$, vertical electric field induced net driving
	forces acting on top and bottom monolayers for each structural snapshot during DPMD
	simulations can be simultaneously determined.\\
	\indent Single FE domains of CdI$_2$ bilayer with $C_3$ symmetry are free of
	off-diagonal BEC components, making it impossible to have in-plane
	interlayer sliding and polarization switching under a vertical electric
	field \cite{ref17}. Breaking the $C_3$ rotation symmetry via the formation
	of a lower-symmetry PE phase can activate the non-zero off-diagonal BEC
	components. In fact, $180^{\circ}$ DWs separating $\pm P$ domains
	characterize the structural features analogous to the PE state \cite{ref29}, which can naturally
	serve as the medium to interconnect the vertical electric field and interlayer
	sliding driving force. Depending on the angles between DW orientation and
	interlayer sliding directions, DW configurations of CdI$_2$ bilayer can be
	categorized into four types, namely $\Sigma_0$-, $\Sigma_{30}$-, $\Sigma_{60}$-
	and $\Sigma_{90}$-types (see Fig.~\ref{figS4}(a) for detailed illustration). The
	ultra-large supercells containing $\pm P$ domains separated by twin DWs are
	constructed. After performing structural optimizations on DW supercells with
	the DP model, $\Sigma_0$-DW configuration free of out-of-plane buckling
	around DW region is determined to be the most energetically favorable (Fig.~\ref{figS4}(b)).\\
	\indent Fig.~\ref{fig3}(a) shows the optimized atomic structure of $\Sigma_0$-DW
	extending along $x$ axis, separating $\pm P$ domains
	with different sliding vectors: $\mathbf{u}(+P)=(0,0)$ and
	$\mathbf{u}(-P)=(0,u_0)$. Fig.~\ref{fig3}(b) displays the evolution of the sliding vector $u_y$ as a
	function of distance $x$ away from the DW. The sliding vector $u_y(x)$ changes
	smoothly from negative to positive values, passing through the PE state
	($u_y = 0$) at the center of the DW. Based on the one-dimensional elastic model,
	which quantitatively describes the competition between interlayer
	stacking and elastic energy \cite{ref33}, $u_y(x)$ curve in Fig.~\ref{fig3}(b) can be well described by the function
	corresponding to the static soliton solution of the sine-Gordon
	equation, as follows:
\begin{equation}
	\resizebox{0.86\linewidth}{!}{$\displaystyle
		u_y(x)=\frac{2u_0}{\pi}\tan^{-1}\!\left\{
		\exp\!\left[\pm\pi\sqrt{2\Delta/\lambda}\,(x-x_0)/u_0\right]
		\right\}$}
	\label{eq:soliton}
\end{equation}
	where $\Delta = E_b$ is the energy barrier along the sliding pathway in Fig.~\ref{fig1}(b),
	$u_0$ is the net sliding distance between $\pm P$ domains, and
	$\lambda$ is the coefficient of the energy cost associated with
	in-plane lattice distortion (the derivation of $\lambda$ is described in supplementary file). As shown in Fig.~\ref{fig3}(b), $u_y(x)$ curve predicted by
	DP can be well fitted by one-dimensional elastic model. The $\Sigma_0$-type DW of the
	$\mathrm{CdI_2}$ bilayer is predicted to have a DW width $w$ about 3 nm, which is narrower than that of other hexagonal sliding
	ferroelectrics (e.g., $w\approx10~nm$ for h-BN
	bilayer \cite{ref29,ref18}).
	\begin{figure*}[t]
		\centering
		\includegraphics[width=1\textwidth]{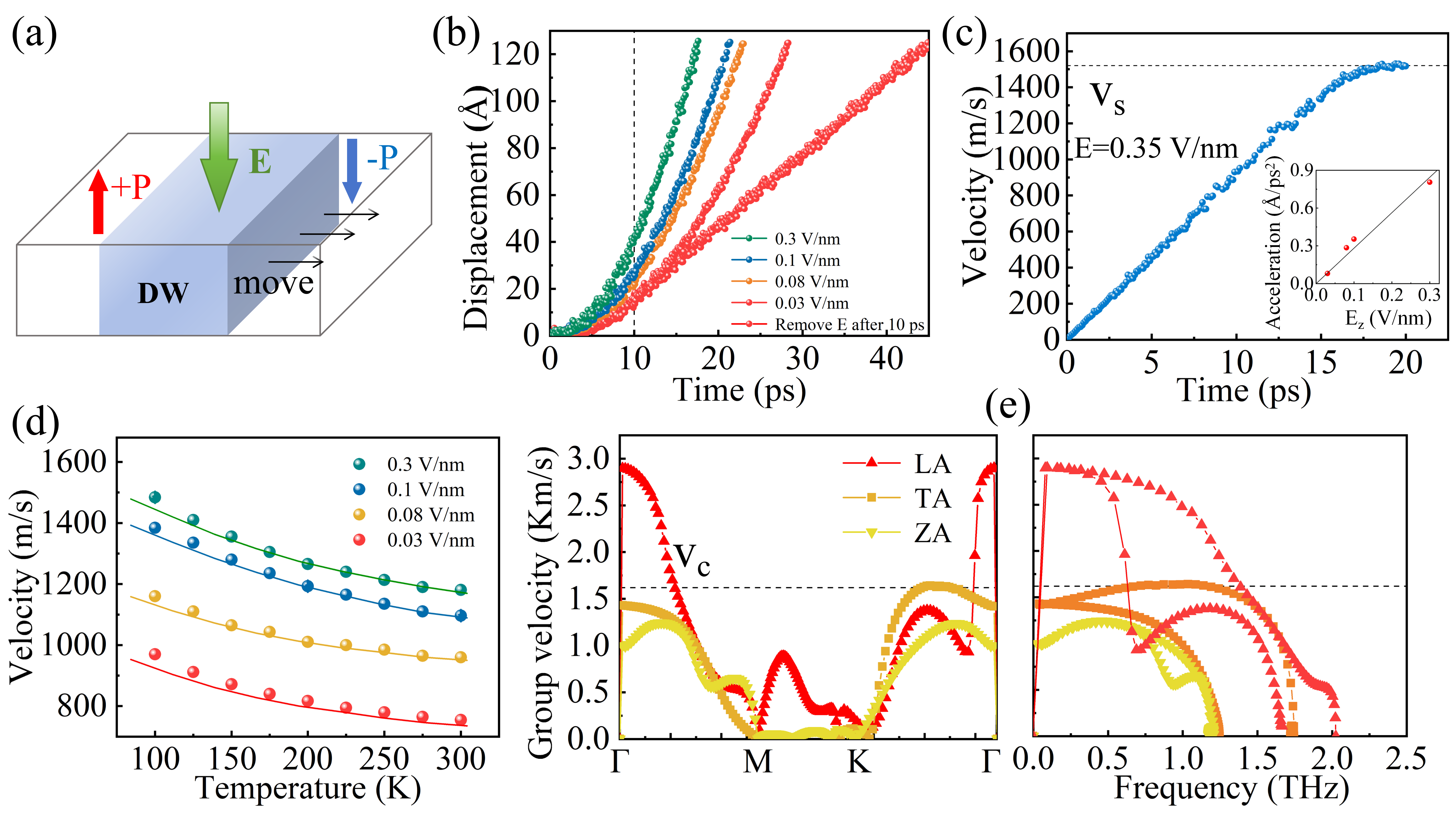}
		\caption{DW motion dynamics of the sliding ferroelectric $\mathrm{CdI_2}$
			bilayer. (a) Schematic for motion of a $\Sigma_0$-type DW under a
			vertical electric field $E_z$. (b) Time dependent evolution of DW
			motion distance under different $E_z$, obtained from DPMD simulations
			performed around 300~K. When $E_z$ is turned off at 10 ps, the DW still keeps the uniform motion under a constant velocity. (c) Time evolution of the DW velocity under the large electric field
			$E_z = 0.35$~V/nm; the acceleration gradually decreases as the velocity
			approaches $v_s$. Inset: DW acceleration measured at different $E_z$
			before DW velocity saturates, where the acceleration magnitude
			is proportional to $E_z$. (d) Variation of the DW motion velocity as a function of temperature,
			obtained from DPMD simulations performed on the $\mathrm{CdI_2}$
			bilayer under different $E_z$. (e) The
			dispersion of group velocities for three acoustic modes among 2D Brillouin zone
			of $\mathrm{CdI_2}$ bilayer, and the variation of group velocities
			for all acoustic modes as a function of phonon frequencies. The
			maximal group velocity of the TA mode that limits the DW motion
			velocity of the $\mathrm{CdI_2}$ bilayer is indicated by the dashed
			line.  }
		\label{fig4}
	\end{figure*}
	Combining the fitted analytical function $Z_{zy}(u_x,u_y)$ for the off-diagonal
	BEC components with the displacement vector $u_y(x)$ across the DW, the
	vertical-electric-field-induced sliding driving force $F_y$ for the DW
	configuration can be rigorously determined. As shown in Fig.~\ref{fig3}(c),
	under a vertical electric field $E_z = 0.3$~V/nm, only atoms near the DW
	experience the net driving force $F_y$ along the interlayer sliding direction. The magnitude of $F_y$ varies with the sliding
	displacement $u_y$, reaching a maximum near the DW center, whereas
	single FE domains away from DW experience no sliding driving
	force at all. Accordingly, the unique polarization switching scenario
	for the hexagonal sliding ferroelectric $\mathrm{CdI_2}$ bilayer is determined: without formation of a lower-symmetry DW
	that can break $C_3$ rotational symmetry, the out-of-plane polarizations of
	single FE domains with ideal hexagonal symmetry cannot be switched by
	the vertical electric field. Instead, sliding ferroelectricity switching
	is realized by electric field driven DW motion (Fig.~\ref{fig3}(d)). Such
	DW motion induced polarization switching becomes more evident in the
	time dependent structure evolution predicted by DPMD simulations.
	As shown in Fig.~\ref{fig3}(e), under the vertical electric field
	$E_z=0.03$~V/nm, the twin DWs within $\mathrm{CdI_2}$
	bilayer supercell experience driving forces oriented along the $\pm y$ axes and
	therefore displace along opposite directions. After 30~ps, the twin DWs annihilate with each other, and 
	$\mathrm{CdI_2}$ bilayer is poled into a single domain without DWs.
	
	As polarization switching is mediated by DW motion (schematic diagram shown in Fig.~\ref{fig4}(a)), the response speed
	for the switching of sliding ferroelectricity in the
	$\mathrm{CdI_2}$ bilayer under $E_z$ is
	determined by the velocity of DW motion. Owing to the
	nearly barrierless and superlubric DW motion in sliding ferroelectric
	materials \cite{ref17}, an ultrahigh DW velocity can be expected for the
	$\mathrm{CdI_2}$ bilayer. The electric field driven DW motion kinetics
	in the $\mathrm{CdI_2}$ bilayer are explored by performing DPMD
	simulations on $\Sigma_0$-type DW configurations and implementing the
	sliding vector dependent $Z_{zy}(u_x,u_y)$ functions, so that a finite
	$E_z$ can be transformed into real time evolving driving forces acting
	on different atoms around the DW. Fig.~\ref{fig4}(b) displays the variation of DW motion distance as a function of simulation time, predicted by DPMD simulations performed around 300~K. The larger electric field corresponds to the stronger sliding driving forces, leading to the faster motion of DW. Specifically, under the ultra-high $E_z = 0.35$~V/nm, DW velocity increases almost linearly with time, corresponding to motion under the constant acceleration (Fig.~\ref{fig4}(c)). The acceleration of DW gradually decreases to zero as DW velocity approaches the saturated value ($v_s$). Before DW velocity reaches $v_s$, the corresponding acceleration magnitude is proportional to electric field $E_z$, indicating sliding driving force induced by $E_z$ is not the prerequisite to keep DW moving. In fact, even when $E_z$ is removed before the DW velocity reaches $v_s$, DW continues to move at the same velocity with nearly zero damping.
	
	After performing a series of DPMD simulations on $\Sigma_0$-type DW
	configurations over a wide range of temperatures and electric fields
	$E_z$, the dependence of the saturated DW velocity $v_s$ on
	temperature and $E_z$ is summarized in Fig.~\ref{fig4}(d). Remarkably, under
	the same $E_z$, $v_s$ of the DW increases at lower temperature. This
	unique cooling enhanced DW velocity feature is in sharp contrast to
	the creep-like DW motion behavior in conventional ferroelectric
	perovskites, where domain velocities are enhanced at higher temperature \cite{ref34}. Recalling the superlubric DW
	motion in sliding ferroelectrics, $E_z$-induced sliding driving force is not required to
	maintain uniform DW motion. Instead, it balances the kinetic friction
	$F_k$ between the 2D superlubric interfaces under steady-state sliding
	conditions \cite{ref35,ref36}, which is given by:
	\begin{equation}
		F_k \propto v_{s}\sqrt{c_h h^4 + c_T(k_B T)^2},
		\label{eq:friction}
	\end{equation}
	where $h$ is corrugation height, $c_h$ and $c_T$ are material-dependent parameters. Based on the linear relation between the electric field $E_z$ and DW motion acceleration magnitude (inset of Fig.~\ref{fig4}(c)), $E_z$
	should be linearly proportional to the sliding driving force as well
	as to the kinetic friction $F_k$ ($E_z \propto F_k$). Therefore, the
	dependence of $v_s$ on temperature $T$ and electric field $E_z$ is
	formulated as:
	\begin{equation}
		v_{s} \propto \frac{E_{z}}{\sqrt{\gamma E_z^{\theta} + c_T(k_B T)^2}},
		\label{eq:v-E-T}
	\end{equation}
	where $\gamma E_z^{\theta}$ accounts for the modulation on $h$ by the vertical electric field. All $v_s$
	data obtained from DPMD simulations under different $E_z$ and
	temperatures $T$ can be well fitted by Eq.~(\ref{eq:v-E-T}) with $\theta = 1$, confirming the superlubric nature of DW
	motion in $\mathrm{CdI_2}$ bilayer. The enhanced DW velocity at lower temperature can be rationalized
	by the reduced friction and suppressed thermal corrugation within the
	structurally superlubric 2D interfaces \cite{ref37}.
	The highest DW velocity about 1500~m/s is achieved when
	$\mathrm{CdI_2}$ bilayer is under $E_z=0.35$~V/nm around 100~K. Such a
	DW velocity is much lower than those from typical hexagonal sliding
	ferroelectrics (e.g., h-BN and 3R-MoS$_2$ bilayers), which exhibit the
	ultrahigh $v_s$ up to 4000~m/s \cite{ref29,ref18}.
	
	Although the $\mathrm{CdI_2}$ bilayer has a smaller DW width than h-BN
	or 3R-MoS$_2$ sliding ferroelectrics (3~nm \textit{vs} 10~nm), it
	indeed exhibits a lower DW velocity. The inverse relationship between
	DW width and velocity established for bulk ferroelectric perovskites
	\cite{ref19} does not hold for 2D sliding ferroelectrics.
	Then a fundamental question is raised: which physical quantity truly
	determines the upper limit of the DW velocity for sliding
	ferroelectric materials? DW motion induced polarization switching in
	the $\mathrm{CdI_2}$ bilayer is facilitated by the sliding of the top
	and bottom monolayers along opposite in-plane directions with equal
	magnitude, which is analogous to the atomic displacement pattern
	involved in the transverse acoustic (TA) phonon mode near the
	Brillouin zone boundary. Therefore, the moving DW in the
	$\mathrm{CdI_2}$ bilayer can be described as a coherent wave packet for TA phonon branch with a characteristic group velocity $v_c$.
	Based on the time-dependent soliton solution of the Lorentz-invariant
	sine-Gordon equation, the energy of DW moving at velocity $v$ is
	given by \cite{ref18}
	\begin{equation}
		E(v)=\frac{E_0}{\sqrt{1-v^2/v_c^2}},
	\end{equation}
	where $E_0$ is the static DW energy. Clearly, $E(v)$
	diverges when the DW velocity $v$ approaches $v_c$. Therefore, the
	group velocity of the TA phonon branch sets the intrinsic upper limit
	for the DW velocity in sliding ferroelectrics. Fig.~\ref{fig4}(e) displays the
	simulated group velocities for three acoustic phonon branches of the
	$\mathrm{CdI_2}$ bilayer. The TA mode reaches the maximal group
	velocity $v_c\approx1650$~m/s along the $\Gamma$--K reciprocal path at
	a frequency around 1.02~THz. This maximal $v_c$ is just above the
	saturated DW velocity ($v_s\approx1500$~m/s) obtained from DPMD
	simulations, validating the physical basis for treating the moving DW
	as a wave packet of the TA mode.
	
	Based on the coherent phonon wave packet model, a practical criterion is proposed for
	exploring sliding ferroelectrics with ultrafast DW velocity. Under the
	long-wavelength approximation, the group velocity of the TA mode can be
	approximated as $v_c\propto\omega/q$, where $\omega$ is the frequency
	of the TA phonon at wave vector $q$. The ultrahigh $v_c$ for TA modes
	requires light elements with small atomic masses and large in-plane
	stiffness arising from strong intralayer covalent bonds. Therefore, superlubric DW motion with ultrahigh velocity awaits detection in hexagonal sliding ferroelectrics such as 3R-BN \cite{ref38,ref39}, rhombohedral graphene multilayers \cite{ref40,ref47}, and
	rhombohedral h-BN/graphene heterostructures \cite{ref41}.
	\section{Conclusion}
	To summarize, the hexagonal $\mathrm{CdI_2}$ bilayer is demonstrated
	as a new 2D sliding ferroelectric material, whose polarization
	switching dynamics under the vertical electric field has been
	systematically investigated using first-principles calculations,
	large-scale DPMD simulations, and symmetry
	analysis. Single domain properties of the $\mathrm{CdI_2}$ bilayer
	were simulated by first-principles calculations, revealing the
	tensorial nature of its off-diagonal BEC components. Under the
	symmetry constraint imposed by the out-of-plane $C_3$ rotation, the
	polarization of a single ferroelectric domain is not switchable under
	a vertical electric field. Formation of a lower-symmetry DW structure
	can activate the off-diagonal BEC components, thereby converting the
	vertical electric field into the net sliding driving forces. The
	deterministic role of DW motion in facilitating polarization switching,
	together with the superlubric motion of the DW in the
	$\mathrm{CdI_2}$ bilayer, is well revealed by DPMD simulations, where the dynamic off-diagonal
	BEC components are implemented to capture the position-dependent and
	time-evolving sliding driving forces during DW motion. Owing to the
	superlubric motion of DWs, a high DW velocity is predicted
	for the $\mathrm{CdI_2}$ bilayer, which can be further enhanced upon
	cooling. Moreover, we identify the group velocity of the TA phonon as
	the fundamental upper bound governing the DW velocity. A practical
	guideline for exploring novel sliding ferroelectrics with ultrahigh
	field driven DW velocity and ultrafast device response speed is also
	proposed.
	
	\section*{Acknowledgments}
	This work was supported by the National Natural Science Foundation of China (Grant No. 12674118), the XJTU Research Fund for AI Science (Grant No. 2025YXYC011) and State Key Laboratory of Electrical Insulation and Power Equipment (Grant No. EIPE26318). The authors acknowledge Dr. Changming Ke and Prof. Shi Liu from Westlake University for helpful discussions and the Hefei Advanced Computing Center for computational support.
	
	\section*{Data availability}
	The data that support the findings of this article are not publicly available. The data are available from the authors upon reasonable request.
	
	\nocite{apsrev42Control}
	\bibliographystyle{apsrev4-2}
	\bibliography{main}

@CONTROL{apsrev42Control,
	title  = "1",
	pages  = "1",
	eprint = "1",
}

@article{ref1,
	author  = {Dawber, M. and Rabe, K. M. and Scott, J. F.},
	title   = {Physics of thin-film ferroelectric oxides},
	journal = {Rev. Mod. Phys.},
	volume  = {77},
	pages   = {1083--1130},
	year    = {2005},
	doi     = {10.1103/RevModPhys.77.1083}
}

@article{ref2,
	author  = {Martin, L. W. and Rappe, A. M.},
	title   = {Thin-film ferroelectric materials and their applications},
	journal = {Nat. Rev. Mater.},
	volume  = {2},
	pages   = {16087},
	year    = {2017},
	doi     = {10.1038/natrevmats.2016.87}
}

@article{ref3,
	author  = {Fong, D. D. and Stephenson, G. B. and Streiffer, S. K. and Eastman, J. A. and Auciello, O. and Fuoss, P. H. and Thompson, C.},
	title   = {Ferroelectricity in ultrathin perovskite films},
	journal = {Science},
	volume  = {304},
	pages   = {1650--1653},
	year    = {2004},
	doi     = {10.1126/science.1098252}
}

@article{ref4,
	author  = {Junquera, J. and Ghosez, P.},
	title   = {Critical thickness for ferroelectricity in perovskite ultrathin films},
	journal = {Nature},
	volume  = {422},
	pages   = {506--509},
	year    = {2003},
	doi     = {10.1038/nature01501}
}

@article{ref5,
	author  = {Yasuda, K. and Wang, X. and Watanabe, K. and Taniguchi, T. and Jarillo-Herrero, P.},
	title   = {Stacking-engineered ferroelectricity in bilayer boron nitride},
	journal = {Science},
	volume  = {372},
	pages   = {1458--1462},
	year    = {2021},
	doi     = {10.1126/science.abd3230}
}

@article{ref6,
	author  = {Vizner Stern, M. and Waschitz, Y. and Cao, W. and Nevo, I. and Watanabe, K. and Taniguchi, T. and Sela, E. and Urbakh, M. and Hod, O. and Ben Shalom, M.},
	title   = {Interfacial ferroelectricity by van der {Waals} sliding},
	journal = {Science},
	volume  = {372},
	pages   = {1462--1466},
	year    = {2021},
	doi     = {10.1126/science.abe8177}
}

@article{ref7,
	author  = {Sui, F. and Jin, M. and Zhang, Y. and Qi, R. and Wu, Y.-N. and Huang, R. and Yue, F. and Chu, J.},
	title   = {Sliding ferroelectricity in van der {Waals} layered {$\gamma$-InSe} semiconductor},
	journal = {Nat. Commun.},
	volume  = {14},
	pages   = {36},
	year    = {2023},
	doi     = {10.1038/s41467-022-35490-0}
}

@article{ref8,
	author  = {Fakhera, Fahmida and Conquest, Oliver J. and Verdi, Carla and Stampfl, Catherine},
	title   = {Ferroelectricity in layered {GaSe}: Intralayer and interlayer sliding},
	journal = {Phys. Rev. Mater.},
	volume  = {9},
	pages   = {054402},
	year    = {2025},
	doi     = {10.1103/PhysRevMaterials.9.054402}
}

@article{ref9,
	author  = {Wang, Xirui and Yasuda, Kenji and Zhang, Yang and Liu, Song and Watanabe, Kenji and Taniguchi, Takashi and Hone, James and Fu, Liang and Jarillo-Herrero, Pablo},
	title   = {Interfacial ferroelectricity in rhombohedral-stacked bilayer transition metal dichalcogenides},
	journal = {Nat. Nanotechnol.},
	volume  = {17},
	number  = {4},
	pages   = {367--371},
	year    = {2022},
	doi     = {10.1038/s41565-021-01059-z}
}

@article{ref10,
	author  = {Jindal, A. and Saha, A. and Li, Z. and Taniguchi, T. and Watanabe, K. and Hone, J. C. and Birol, T. and Fernandes, R. M. and Dean, C. R. and Pasupathy, A. N. and Rhodes, D. A.},
	title   = {Coupled ferroelectricity and superconductivity in bilayer {Td-MoTe2}},
	journal = {Nature},
	volume  = {613},
	pages   = {48--52},
	year    = {2023},
	doi     = {10.1038/s41586-022-05521-3}
}

@article{ref11,
	author  = {Fei, Z. and Zhao, W. and Palomaki, T. A. and Sun, B. and Miller, M. K. and Zhao, Z. and Yan, J. and Xu, X. and Cobden, D. H.},
	title   = {Ferroelectric switching of a two-dimensional metal},
	journal = {Nature},
	volume  = {560},
	pages   = {336--339},
	year    = {2018},
	doi     = {10.1038/s41586-018-0336-3}
}

@article{ref12,
	author  = {Wan, Yi and Hu, Ting and Mao, Xiaoyu and Fu, Jun and Yuan, Kai and Song, Yu and Gan, Xuetao and Xu, Xiaolong and Xue, Mingzhu and Cheng, Xing and Huang, Chengxi and Yang, Jinbo and Dai, Lun and Zeng, Hualing and Kan, Erjun},
	title   = {Room-Temperature Ferroelectricity in {1T$'$}-{ReS$_2$} Multilayers},
	journal = {Phys. Rev. Lett.},
	volume  = {128},
	pages   = {067601},
	year    = {2022},
	doi     = {10.1103/PhysRevLett.128.067601}
}

@article{ref13,
	author  = {Xue, Wuhong and Wang, Peng and Ci, Wenjuan and Guo, Ying and Qu, Jingyuan and Zeng, Zeting and Liu, Tianqi and He, Ri and Cheng, Shaobo and Xu, Xiaohong},
	title   = {Emergence of sliding ferroelectricity in naturally parallel-stacked multilayer {ReSe$_2$} semiconductor},
	journal = {Nat. Commun.},
	volume  = {16},
	pages   = {6313},
	year    = {2025},
	doi     = {10.1038/s41467-025-61756-4}
}

@article{ref14,
	author  = {Bian, Renji and He, Ri and Pan, Er and Li, Zefen and Cao, Guiming and Meng, Peng and Chen, Jiangang and Liu, Qing and Zhong, Zhicheng and Li, Wenwu and Liu, Fucai},
	title   = {Developing fatigue-resistant ferroelectrics using interlayer sliding switching},
	journal = {Science},
	volume  = {385},
	number  = {6704},
	pages   = {57--62},
	year    = {2024},
	doi     = {10.1126/science.ado1744}
}

@article{ref15,
	author  = {Wang, Yue and Zhao, Yu and Zhang, Yifei and Zhang, Liutianyi and Zhong, Zijian and Liu, Sishuo and Hou, Chentao and Liu, Fanxin and Zhang, Bin-Bin and Wei, Zhongming and Liu, Yue-Yang and Wang, Han and Tan, Ping-Heng and Wu, Jiangbin},
	title   = {Giant tunneling electroresistance in sliding ferroelectrics},
	journal = {Science},
	volume  = {393},
	number  = {6816},
	pages   = {1139--1144},
	year    = {2026},
	doi     = {10.1126/science.aeh3697}
}

@article{ref16,
	author  = {Zhang, Qing and Fan, Aiqing and Wang, Yongshuai and Wu, Fan and Li, Lin and Meng, Hong and Geng, Dechao},
	title   = {Emerging frontiers in two-dimensional sliding ferroelectrics},
	journal = {npj 2D Mater. Appl.},
	volume  = {9},
	pages   = {76},
	year    = {2025},
	doi     = {10.1038/s41699-025-00600-1}
}

@article{ref17,
	author  = {Ke, C. and Liu, F. and Liu, S.},
	title   = {Superlubric motion of wavelike domain walls in sliding ferroelectrics},
	journal = {Phys. Rev. Lett.},
	volume  = {135},
	pages   = {046201},
	year    = {2025},
	doi     = {10.1103/jhlq-2dd7}
}

@article{ref18,
	author  = {Shi, Y. and Gao, Y. and Wang, H. and Zhang, B. and Zhong, Z. and He, R.},
	title   = {Soliton-like domain wall motion in sliding ferroelectrics with ultralow damping},
	journal = {Phys. Rev. B},
	volume  = {112},
	pages   = {035421},
	year    = {2025},
	doi     = {10.1103/b91v-r2rc}
}

@article{ref19,
	author  = {Meyer, B. and Vanderbilt, D.},
	title   = {Ab initio study of ferroelectric domain walls in {PbTiO3}},
	journal = {Phys. Rev. B},
	volume  = {65},
	pages   = {104111},
	year    = {2002},
	doi     = {10.1103/PhysRevB.65.104111}
}

@article{ref20,
	author  = {Ai, R. and Guan, X. and Li, J. and Yao, K. and Chen, P. and Zhang, Z. and Duan, X. and Duan, X.},
	title   = {Growth of single-crystalline cadmium iodide nanoplates, {CdI2/MoS2} ({WS2}, {WSe2}) van der {Waals} heterostructures, and patterned arrays},
	journal = {ACS Nano},
	volume  = {11},
	pages   = {3413--3419},
	year    = {2017},
	doi     = {10.1021/acsnano.7b01507}
}

@article{ref21,
	author  = {Chadha, G. K. and Trigunayat, G. C.},
	title   = {Crystal structures of two new polytypes of cadmium iodide with uncommon space-group symmetry},
	journal = {Acta Crystallogr.},
	volume  = {23},
	pages   = {726--729},
	year    = {1967},
	doi     = {10.1107/s0365110x67003597}
}

@article{ref22,
	author  = {Jain, P. C. and Trigunayat, G. C.},
	title   = {Refinements in the method for the structure determination of polytypes: Crystal structure analysis of 11 new cadmium iodide polytypes},
	journal = {Acta Crystallogr. Sect. B},
	volume  = {34},
	pages   = {2677--2684},
	year    = {1978},
	doi     = {10.1107/S0567740878009000}
}

@article{ref23,
	author  = {Chaudhary, S. K. and Chadha, G. K. and Trigunayat, G. C.},
	title   = {Structures of five large-period polytypes of cadmium iodide},
	journal = {Acta Crystallogr. Sect. C},
	volume  = {39},
	pages   = {675--677},
	year    = {1983},
	doi     = {10.1107/s0108270183005892}
}

@article{ref24,
	author  = {Kityk, I. V. and Pyroha, S. A. and Mydlarz, T. and Kasperczyk, J. and Czerwi{\'n}ski, M.},
	title   = {Magnetic field induced ferroelectricity in copper doped {CdI2} single crystals},
	journal = {Ferroelectrics},
	volume  = {205},
	pages   = {107--118},
	year    = {1998},
	doi     = {10.1080/00150199808228391}
}

@article{ref25,
	author  = {Ye, F. and Li, Q. and Lu, Z. and Chen, X. and Li, Y. and Wang, H. and You, L. and Gou, G.},
	title   = {Distinguishing polarization orientation via second-harmonic generation in the potential sliding ferroelectric {SnP2S6}},
	journal = {Phys. Rev. B},
	volume  = {113},
	pages   = {214111},
	year    = {2026},
	doi     = {10.1103/7nss-37z7}
}

@article{ref26,
	author  = {Dai, Jiawen and Liu, Beituo and Sui, Fengrui and Yang, Zihao and Jia, Shujing and Yu, Yilun and Jin, Rong and Jiang, Rongping and Ai, Siyuan and Wu, Menghao and Tomm, Jens W. and Qi, Ruijuan and Chu, Junhao and Yue, Fangyu and Hu, Weida},
	title   = {Interfacial ferroelectricity at naturally-formed van der Waals interfaces},
	journal = {Nat. Commun.},
	volume  = {17},
	pages   = {11403},
	year    = {2026},
	doi     = {10.1038/s41467-026-78336-9}
}

@article{ref27,
	author  = {Meyer, B. and Vanderbilt, D.},
	title   = {Ab initio study of {BaTiO3} and {PbTiO3} surfaces in external electric fields},
	journal = {Phys. Rev. B},
	volume  = {63},
	pages   = {205426},
	year    = {2001},
	doi     = {10.1103/PhysRevB.63.205426}
}

@article{ref28,
	author  = {Chen, Xinfeng and Ding, Xinkai and Gou, Gaoyang and Zeng, Xiao Cheng},
	title   = {Strong Sliding Ferroelectricity and Interlayer Sliding Controllable Spintronic Effect in Two-Dimensional {HgI2} Layers},
	journal = {Nano Lett.},
	volume  = {24},
	number  = {10},
	pages   = {3089--3096},
	year    = {2024},
	doi     = {10.1021/acs.nanolett.3c04869}
}

@article{ref29,
	author  = {He, Ri and Zhang, Bingwen and Wang, Hua and Li, Lei and Tang, Ping and Bauer, Gerrit and Zhong, Zhicheng},
	title   = {Ultrafast switching dynamics of the ferroelectric order in stacking-engineered ferroelectrics},
	journal = {Acta Mater.},
	volume  = {262},
	pages   = {119416},
	year    = {2024},
	doi     = {10.1016/j.actamat.2023.119416}
}

@article{ref42,
	author  = {Wang, Ziwen and Dong, Shuai},
	title   = {Polarization switching in sliding ferroelectrics: Roles of fluctuation and domain wall},
	journal = {Phys. Rev. B},
	volume  = {111},
	pages   = {L201406},
	year    = {2025},
	doi     = {10.1103/PhysRevB.111.L201406}
}

@article{ref43,
	author  = {Gonze, X. and Lee, C.},
	title   = {Dynamical matrices, Born effective charges, dielectric permittivity tensors, and interatomic force constants from density-functional perturbation theory},
	journal = {Phys. Rev. B},
	volume  = {55},
	pages   = {10355--10368},
	year    = {1997},
	doi     = {10.1103/PhysRevB.55.10355}
}

@article{ref44,
	author  = {Ghosez, Ph. and Michenaud, J.-P. and Gonze, X.},
	title   = {Dynamical atomic charges: The case of {ABO$_3$} compounds},
	journal = {Phys. Rev. B},
	volume  = {58},
	pages   = {6224--6240},
	year    = {1998},
	doi     = {10.1103/PhysRevB.58.6224}
}

@article{ref32,
	author  = {Deng, Shihan and Yu, Hongyu and Ji, Junyi and Xu, Changsong and Xiang, Hongjun},
	title   = {Deterministic and efficient switching of sliding ferroelectrics},
	journal = {Phys. Rev. B},
	volume  = {111},
	pages   = {174105},
	year    = {2025},
	doi     = {10.1103/PhysRevB.111.174105}
}

@article{ref33,
	author  = {Tang, Ping and Bauer, Gerrit E. W.},
	title   = {Sliding Phase Transition in Ferroelectric van der {Waals} Bilayers},
	journal = {Phys. Rev. Lett.},
	volume  = {130},
	pages   = {176801},
	year    = {2023},
	doi     = {10.1103/PhysRevLett.130.176801}
}

@article{ref34,
	author  = {Liu, Shi and Grinberg, Ilya and Rappe, Andrew M.},
	title   = {Intrinsic ferroelectric switching from first principles},
	journal = {Nature},
	volume  = {534},
	pages   = {360--363},
	year    = {2016},
	doi     = {10.1038/nature18286}
}

@article{ref35,
	author  = {Wang, J. and Khosravi, A. and Vanossi, A. and Tosatti, E.},
	title   = {Colloquium: Sliding and pinning in structurally lubric {2D} material interfaces},
	journal = {Rev. Mod. Phys.},
	volume  = {96},
	pages   = {011002},
	year    = {2024},
	doi     = {10.1103/RevModPhys.96.011002}
}

@article{ref36,
	author  = {Wang, J. and Ma, M. and Tosatti, E.},
	title   = {Kinetic friction of structurally superlubric {2D} material interfaces},
	journal = {J. Mech. Phys. Solids},
	volume  = {180},
	pages   = {105396},
	year    = {2023},
	doi     = {10.1016/j.jmps.2023.105396}
}

@article{ref37,
	author  = {Guerra, R. and Tartaglino, U. and Vanossi, A. and Tosatti, E.},
	title   = {Ballistic nanofriction},
	journal = {Nat. Mater.},
	volume  = {9},
	pages   = {634--637},
	year    = {2010},
	doi     = {10.1038/nmat2798}
}

@article{ref38,
	author  = {Wang, Li and Qi, Jiajie and Wei, Wenya and Wu, Mengqi and Zhang, Zhibin and Li, Xiaomin and Sun, Huacong and Guo, Quanlin and Cao, Meng and Wang, Qinghe and Zhao, Chao and Sheng, Yuxuan and Liu, Zhetong and Wu, Muhong and Xu, Zhi and Wang, Wenlong and Hong, Hao and Wang, Zhu-Jun and Xu, Xiaozhi and Ding, Feng and Zheng, Xiaorui and Liu, Kaihui and Bai, Xuedong},
	title   = {Bevel-edge epitaxy of ferroelectric rhombohedral boron nitride single crystal},
	journal = {Nature},
	volume  = {629},
	pages   = {74--79},
	year    = {2024},
	doi     = {10.1038/s41586-024-07286-3}
}

@article{ref39,
	author  = {Qi, Jiajie and Gu, Tian and Tu, Jingfang and Yang, Qiu and Guo, Quanlin and Guo, Liangliang and Wu, Pan and Chen, Le and Zhang, Mingkang and Zhao, Chong},
	title   = {Single-crystal rhombohedral boron nitride wafers for integrated sliding ferroelectric memory},
	journal = {Nat. Nanotechnol.},
	volume  = {21},
	pages   = {1582--1588},
	year    = {2026},
	doi     = {10.1038/s41565-026-02280-4}
}

@article{ref40,
	author  = {Yang, Liu and Ding, Shiping and Gao, Jinhua and Wu, Menghao},
	title   = {Atypical Sliding and Moir{\'e} Ferroelectricity in Pure Multilayer Graphene},
	journal = {Phys. Rev. Lett.},
	volume  = {131},
	pages   = {096801},
	year    = {2023},
	doi     = {10.1103/PhysRevLett.131.096801}
}

@article{ref41,
	author  = {Lin, Fanrong and Xuan, Xiaoyu and Cao, Zhonghan and Zhang, Zhuhua and Liu, Ying and Xue, Minmin and Hang, Yang and Liu, Xin and Zhao, Yizhou and Gao, Libo and Guo, Wanlin and Liu, Yanpeng},
	title   = {Room temperature ferroelectricity in monolayer graphene sandwiched between hexagonal boron nitride},
	journal = {Nat. Commun.},
	volume  = {16},
	number  = {1},
	pages   = {1189},
	year    = {2025},
	doi     = {10.1038/s41467-025-56065-9}
}

@article{ref49,
	author  = {Li, Lei and Wu, Menghao},
	title   = {Binary compound bilayer and multilayer with vertical polarizations: two-dimensional ferroelectrics, multiferroics, and nanogenerators},
	journal = {ACS Nano},
	volume  = {11},
	pages   = {6382--6388},
	year    = {2017},
	doi     = {10.1021/acsnano.7b02756}
}

@article{ref45,
	author  = {Wu, Menghao and Li, Ju},
	title   = {Sliding ferroelectricity in {2D} van der {Waals} materials: Related physics and future opportunities},
	journal = {Proc. Natl. Acad. Sci. U.S.A.},
	volume  = {118},
	pages   = {e2115703118},
	year    = {2021},
	doi     = {10.1073/pnas.2115703118}
}

@article{ref46,
	author  = {Mao, Jiawei and Jia, Yinglu and Gou, Gaoyang and Liu, Shi and Zeng, Xiao Cheng},
	title   = {Enabling Intrinsic Antiferroelectricity in Two-Dimensional {NbOCl$_2$}: Molecular Dynamics Simulations Based on Deep Learning Interatomic Potential},
	journal = {Chin. Phys. Lett.},
	volume  = {43},
	pages   = {010703},
	year    = {2026},
	doi     = {10.1088/0256-307X/43/1/010703}
}

@article{ref47,
	author  = {Roy, Nirmal and Ying, Penghua and Atri, Simon Salleh and Sharaby, Yoav and Raab, Noam and Yeo, Youngki and Watanabe, Kenji and Taniguchi, Takashi and Urbakh, Michael and Hod, Oded and Ben Shalom, Moshe},
	title   = {Switching graphitic polytypes in elastically coupled cavities},
	journal = {Nat. Nanotechnol.},
	volume  = {21},
	number  = {4},
	pages   = {530--537},
	year    = {2026},
	doi     = {10.1038/s41565-025-02121-w}
}

@article{ref48,
	author  = {Bennett, Daniel and Ghosez, Philippe},
	title   = {Asymmetric dynamical charges in two-dimensional ferroelectrics},
	journal = {Phys. Rev. B},
	volume  = {110},
	number  = {4},
	pages   = {L041101},
	year    = {2024},
	doi     = {10.1103/PhysRevB.110.L041101}
}
\end{document}